\ifdefined\reviewmode
\documentclass[12pt,draftclsnofoot,onecolumn]{IEEEtran}
\else
\documentclass[journal]{IEEEtran}
\fi

\usepackage{amsmath,amssymb,amsfonts}
\usepackage{algorithm}
\usepackage{algorithmic}
\usepackage{graphicx}
\usepackage[caption=false,font=footnotesize]{subfig}
\usepackage{cite}
\usepackage{booktabs}
\usepackage{array}
\usepackage{bm}
\usepackage{stfloats}
\usepackage{xcolor}
\usepackage{makecell}
\usepackage[colorlinks=true,citecolor=blue,linkcolor=black,urlcolor=blue]{hyperref}

\newif\ifrevision
\revisiontrue   

\newcommand{\redref}[1]{\hyperref[#1]{\textcolor{red}{\ref*{#1}}}}
\newcommand{\redeqref}[1]{\hyperref[#1]{\textcolor{red}{\upshape(\ref*{#1})}}}
\makeatletter
\renewcommand{\tagform@}[1]{%
	\maketag@@@{\textcolor{red}{(\ignorespaces#1\unskip\@@italiccorr)}}%
}
\let\manuscriptorigmakecaption\@makecaption
\def\manuscriptfigurecaptype{figure}
\def\manuscripttablecaptype{table}
\long\def\@makecaption#1#2{%
	\ifx\@captype\manuscriptfigurecaptype
	\manuscriptorigmakecaption{\textcolor{red}{#1}}{#2}%
	\else\ifx\@captype\manuscripttablecaptype
	\manuscriptorigmakecaption{\textcolor{red}{#1}}{#2}%
	\else
	\manuscriptorigmakecaption{#1}{#2}%
	\fi\fi
}
\makeatother

\graphicspath{{./}{./figures/}}
\makeatletter
\renewcommand{\section}{\@startsection{section}{1}{\z@}%
	{2.5ex plus 2.0ex minus 1.0ex}%
	{0.7ex plus 0.8ex minus 0ex}%
	{\normalfont\normalsize\centering\scshape}}
\renewcommand{\subsection}{\@startsection{subsection}{2}{\z@}%
	{2.8ex plus 2.0ex minus 1.0ex}%
	{0.7ex plus 0.5ex minus 0ex}%
	{\normalfont\normalsize\itshape}}
\newcommand{\compactsection}{\@startsection{section}{1}{\z@}%
	{0.5ex}%
	{0.5ex}%
	{\normalfont\normalsize\centering\scshape}}
\newcommand{\compactsubsection}{\@startsection{subsection}{2}{\z@}%
	{0.5ex}%
	{0.5ex}%
	{\normalfont\normalsize\itshape}}
\makeatother
\ifdefined\reviewmode
\selectfont
\fi

\newcommand{\vct}[1]{\mathbf{#1}}
\newcommand{\calA}{\mathcal A}
\newcommand{\calB}{\mathcal B}
\newcommand{\calE}{\mathcal E}

\newcommand{\calI}{\mathcal I}
\newcommand{\calJ}{\mathcal J}
\newcommand{\calK}{\mathcal K}
\newcommand{\calM}{\mathcal M}
\newcommand{\calP}{\mathcal P}

\newcommand{\calS}{\mathcal S}
\newcommand{\calU}{\mathcal U}

\newcommand{\q}{\vct{q}}

\begin{document}
	\bstctlcite{IEEEexample:BSTcontrol}
	
	\title{Air-Ground Cooperative Mobile Rotatable Antenna Arrays for Reliable Post-Disaster UAV Delivery}
	
	\author{Ping~Huang$^{1}$,
		Bin~Duo$^{1}$,~\IEEEmembership{Member,~IEEE,}
		Junsong~Luo$^{1}$, \\ Hengqi~Hu$^{1}$, Jin~Ning$^{1}$,
		and~Xiaojun~Yuan$^{2}$,~\IEEEmembership{Fellow,~IEEE}
		\thanks{$^{1}$P. Huang, B. Duo, J. Luo, H. Hu, and J. Ning are with the College of Computer Science and Cyber Security, Chengdu University of Technology, Chengdu 610059, China. $^{2}$X. Yuan is with the National Key Laboratory of Wireless Communications, University of Electronic Science and Technology of China, Chengdu 611731, China.}
	}
	
	\maketitle
	
	\begin{abstract}
		We consider an unmanned aerial vehicle (UAV)-enabled post-disaster emergency supply delivery scenario, where damaged terrestrial infrastructure and obstructed radio propagation make it difficult to maintain reliable command-and-control (C2) connectivity for delivery UAVs (D-UAVs). To address this challenge, we propose an air-ground cooperative mobile rotatable antenna array (RAA) system. The system comprises an RAA-equipped unmanned ground vehicle (UGV) that performs delivery tasks and provides C2 support for the D-UAVs, and an RAA-equipped UAV base station (UAV-BS) that provides complementary C2 support for the D-UAVs. To balance C2 assurance and delivery performance in post-disaster, we optimize UGV/D-UAV delivery task assignment and visit sequencing, D-UAVs/UGV/UAV-BS trajectories, RAA-element assignment and array orientation of UGV and UAV-BS, accounting for the minimum signal-to-noise ratio (SNR) across all C2 links, mission completion time, task lateness, and propulsion energy. To handle combinatorial delivery planning and trajectory--RAA orientation coupling, we propose a C2-aware feasibility-driven genetic algorithm--alternating optimization (CF-GAAO) solution. Under a severe fade margin representative of challenging post-disaster propagation environments, it maintains a mean minimum C2 SNR of $16.82$ dB with only $0.023\%$ outage, outperforming the benchmark schemes.
	\end{abstract}
	
	\begin{IEEEkeywords}
		Command-and-control (C2), emergency delivery, rotatable antenna array (RAA), UAV trajectory optimization.
	\end{IEEEkeywords}
	
	\section{Introduction}
	
	Unmanned aerial vehicles (UAVs) can be rapidly deployed and can bypass damaged or blocked road networks, making them well suited to post-disaster emergency-supply delivery. A fundamental challenge, however, is maintaining reliable command-and-control (C2) connectivity throughout the delivery mission. Degraded or interrupted C2 links may cause delivery failures and, more critically, create secondary risks for affected populations. Reliable C2 connectivity for delivery UAVs (D-UAVs) is therefore a prerequisite for successful post-disaster emergency-supply delivery.
	
	Existing studies on communication-link assurance for UAV delivery can be broadly grouped into two directions. The first uses radio maps or real-time link-state information to characterize communication coverage and incorporates link quality into delivery sequencing and trajectory planning, thereby reducing the risk of link outages \cite{wu2026radiomapdelivery,yu2024radiomap,kong2024radiomap}. The second explores emerging flexible and reconfigurable antenna technologies. In a representative pinching-antenna system (PASS), signals travel along a low-loss dielectric waveguide and radiate from selected points near the UAV, shortening the remaining free-space path. Based on this mechanism, \cite{lv2026passdelivery} jointly optimizes pinching-antenna activation and UAV delivery sequencing to maintain reliable C2 transmission while accounting for UAV energy consumption.
	
	However, post-disaster UAV delivery is typically characterized by damaged terrestrial communication infrastructure, rapidly varying coverage conditions, and disrupted road access. Consequently, radio-map-based methods depend on surviving infrastructure and can only adapt delivery operations to available coverage rather than restore missing coverage. Although PASS can reduce free-space propagation loss by activating pinching antennas near the UAV along a fixed waveguide, its support range is constrained by the waveguide deployment and length, limiting its applicability to large-scale dynamic missions and areas without prior deployment. By contrast, another emerging antenna technology, the rotatable antenna array (RAA), can dynamically redirect its directional gain through mechanical orientation control \cite{li2026raslae,zheng2026racommsensing,zheng2026ra}. Recent studies have integrated RAAs with mobile aerial platforms to enhance UAV transmission and serve dynamic users through joint platform-mobility and RAA-orientation adaptation \cite{zhang2026raammuav, wang2026twotimescale6dara}. Such spatial and angular flexibility is particularly attractive for post-disaster delivery, where severe fading and highly mobile D-UAVs demand adaptive communication support. However, how to jointly utilize the orientation flexibility of RAAs and the mobility of supporting platforms to sustain reliable C2 connectivity and D-UAV delivery under dynamically varying post-disaster conditions remains unexplored.
	
	Motivated by these observations, we consider a post-disaster UAV-enabled emergency-supply delivery scenario and propose an air-ground cooperative mobile RAA system for reliable post-disaster UAV delivery. The system comprises an RAA-equipped unmanned ground vehicle (UGV), which undertakes part of the delivery tasks while providing C2 support for the D-UAVs, and an RAA-equipped UAV base station (UAV-BS), which provides complementary C2 support for D-UAVs. To balance C2 assurance with delivery performance and propulsion cost, we formulate a multi-objective optimization problem that accounts for the minimum signal-to-noise ratio (SNR) across all C2 links, mission completion time, task lateness, and total propulsion energy. This problem jointly optimizes delivery-task assignment and visit sequencing for the UGV and D-UAVs, the trajectories of the D-UAVs, UGV, and UAV-BS, and the RAA-element assignments and array orientations of UGV and UAV-BS. Therefore, this paper proposes a C2-aware feasibility-driven genetic algorithm--alternating optimization (CF-GAAO) solution. Simulation results show that the proposed scheme improves C2 reliability over the benchmarks while maintaining timely D-UAV delivery, with greater advantages under severe post-disaster channel fading.
	
	\compactsection{System Model and Problem Formulation}
	\label{sec:model}
	
	We consider a post-disaster area containing a temporary emergency-supply depot and multiple delivery task points. A partially surviving road network connects only some of these points, while numerous collapsed buildings obstruct both ground access and radio propagation. Emergency supplies stored at the depot must be delivered to the designated task points. Both the D-UAVs and the UGV perform delivery tasks. The D-UAVs serve road-inaccessible points, whereas the UGV serves points connected by the surviving roads. The UGV and UAV-BS also act as communication-support nodes, and both are equipped with RAAs. By adjusting their RAA orientations and element assignments, the two nodes steer directional gain toward the active D-UAVs and cooperatively maintain their C2 links throughout the delivery mission.

	\compactsubsection{Delivery, Mobility, and Energy Model}
	
	Let $\calM=\{1,\ldots,M\}$, $\calU=\{1,\ldots,U\}$, $\calB=\{g,a\}$, and $\calP=\{g\}\cup\calU$ denote the index sets of delivery tasks, D-UAVs, UGV, UAV-BS, and delivery platforms, respectively. And, Let $\calJ=\calU\cup\calB$ index all mobile vehicles. 
	
	We define $T$ as max delivery time $T$ and define time-slot $\Delta>0$, yielding state slots $T=(k-1)\Delta$ indexed by $k\in\calK=\{1,\ldots,K\}$, $K$ is the max index. At slot $k$, vehicle $j\in\calJ$ has 3D position $\vct q_j[k]=[(\vct q_j^{\rm h}[k]),z_j[k]]$, 2D horizontal position $\vct q_j^{\rm h}[k]=[x_j[k],y_j[k]]$, altitude $z_j[k]$, and maximum speed $V_j$. We assume UGV antenna phase center remains at height $z_g=H_g$, while the UAV-BS operates below the altitude limit $z_a=H_a$.
	
	For delivery, let $m\in\calM$ be the delivery task. It has 2D horizontal location $\vct t_m=[x_m,y_m]$, serviced-region radius $r_m$, emergency supplies demand $w_m$, task deadline $D_m$, and serviced-duration $s_m$. And, let $p\in\calP$ be the delivery platform. It has payload capacity denotes $W_p$. 
	
	For notational compactness, we define the delivery schedule as $\vct c=(\vct z,\boldsymbol\pi)$. The binary matrix $\vct z\triangleq\left[z_{m,p}\right]_{m\in\mathcal M,\;p\in\mathcal P}$ specifies task assignment, with $z_{m,p}=1$ assigning task $m$ to platform $p$. For each $p$, $\pi_p$ orders its assigned tasks, and $\boldsymbol\pi=(\pi_p)_{p\in\calP}$ comprises all platform sequences. Let $\vct d=[x_d,y_d]$ denote the 2D temporary emergency-supply depot location. And defining service indicators $\delta_{m,p}[1{:}K-1]$, where $\delta_{m,p}[k]=1$ means that platform $p$ serves task $m$ at slot $k$.
	
	The delivery, mobility, and energy constraints are
	\begingroup
	\setlength{\jot}{0.5pt}
	\setlength{\abovedisplayskip}{3pt}
	\setlength{\belowdisplayskip}{3pt}
	\allowdisplaybreaks[4]
	\begin{align}
		&\vct q_j^{\rm h}[1]=\vct q_j^{\rm h}[K]=\vct d,\quad
		0\le z_u[k]\le H_u^{\rm del},\notag\\
		&\|\vct q_j[k+1]-\vct q_j[k]\|\le V_j\Delta,\quad
		E_j\le\bar E_j,\ j\in\calJ,\notag\\
		&z_{m,p}\in\{0,1\},\quad
		\sum_{p\in\calP}z_{m,p}=1,\quad
		\sum_{m\in\calM}w_mz_{m,p}\le W_p,\notag\\
		&\sum_{k\in\calK}\delta_{m,p}[k]\Delta\ge s_mz_{m,p},\;
		\delta_{m,p}[k]=1\land
		\|\vct q_p^{\rm h}[k]-\vct t_m\|\le r_m,\notag\\
		&\delta_{m,u}[k]=1\land z_u[k]\le H_u^{\rm del}.
		\label{eq:taskmob}
	\end{align}
	\endgroup
	where $u\in\calU$ and $E_j$ denotes the energy consumption of vehicle $j$, and $\bar{E}_j$ represents its maximum allowable energy consumption. Here, $H_u^{\rm del}$ denotes the D-UAV delivery-altitude limit. Finally, we define the C2-active time-slot set of D-UAV $u$ as $\calA_u=\{k\in\calK:\|\vct q_u^{\rm h}[k]-\vct d\|>0~\mathrm m\}$ and the active D-UAV time-slot pair set as $\calI=\{(u,k)\in\calU\times\calK:k\in\calA_u\}$. Thus, all time slots after D-UAV $u$ departs from the depot are regarded as C2-active. We assume $\calI\ne\emptyset$.
	
	We calculate the UGV propulsion energy $E_g$ based on the motion-power model in \cite{mei2006deployment}. Let $E_a$ and $E_u$, denote the rotary-wing propulsion energies of the UAV-BS and D-UAV $u$, respectively, including hover and horizontal/vertical flight which using energy model in \cite{zeng2019rotaryenergy}. The total platform propulsion energy is therefore $E_{\rm tot}=E_g+E_a+\sum_{u\in\calU}E_u$.
	
	\subsection{RAA-enabled Disaster-Severity Aware C2 Channel Model}
	
	The UGV and UAV-BS each carry an $N_{b,x}\times N_{b,y}$ uniform planar array (UPA)-RAA. Here, $N_{b,x}$ and $N_{b,y}$ are the element counts along its two axes, total element counts $N_b=N_{b,x}N_{b,y}$, and element index set $\calE_b=\{1,\ldots,N_b\}$ for $b\in\calB$. Element $e=i_e+(j_e-1)N_{b,x}$ has grid indices $i_e=1,\ldots,N_{b,x}$ and $j_e=1,\ldots,N_{b,y}$; their centered forms are $\bar i_e=i_e-(N_{b,x}+1)/2$ and $\bar j_e=j_e-(N_{b,y}+1)/2$. Let $\vct q_b[k]$ be the array-center position with $j=b$ in $\vct q_j[k]$, and $d_b=\lambda/2$ the element spacing, with $\lambda$ denoting the carrier wavelength. Set $s_g=1$ for the upward-facing UGV panel and $s_a=-1$ for the downward-facing UAV-BS panel; hence, $\vct f_b^0=[0,0,s_b]^{\mathsf T}$ is the reference normal. Following \cite{zheng2026ra}, $\vartheta_b[k]$, $\varphi_b[k]$, and $\Theta_b$ denote the tilt from $\vct f_b^0$, the boresight azimuth from the positive $x$-axis, and the maximum tilt, respectively. The common boresight, zero-roll rotation matrix, and element phase-center position are
	\begin{equation}
		\begin{aligned}
			\vct f_b[k]&=
			[\sin\vartheta_b[k]\cos\varphi_b[k],\!
			\sin\vartheta_b[k]\sin\varphi_b[k],\!
			s_b\cos\vartheta_b[k]]^{\mathsf T},\\
			\vct R_b[k]&=\vct R_z(\varphi_b[k])
			\!\vct R_y(s_b\vartheta_b[k])\!\vct R_z(-\varphi_b[k]),\\
			\vct q_{b,e}[k]&=\vct q_b[k]
			+d_b\vct R_b[k]
			[\bar i_e,\bar j_e,0]^{\mathsf T}.
		\end{aligned}
		\label{eq:raa_geometry}
	\end{equation}
	Here, $\vct R_y(\alpha)$ and $\vct R_z(\alpha)$ are the standard $3\times3$ rotations about the global $y$- and $z$-axes; thus, $\vct R_b[k]$ maps $\vct f_b^0$ to $\vct f_b[k]$ and becomes the identity at zero tilt. The corresponding constraints are
	\begin{equation}
		\begin{aligned}
			&0\le\vartheta_b[k]\le\Theta_b\le\pi/2,\quad
			0\le\varphi_b[k]<2\pi,\\
			&\|\vct f_b[k]\|=\|\vct f_b^0\|=1,\quad
			(\vct f_b[k])^{\mathsf T}\vct f_b^0
			=\cos\vartheta_b[k]\ge\cos\Theta_b,\\
			&\sum_{u\in\calU}y_{b,e,u}[k]\le1,\quad
			y_{b,e,u}[k]\in\{0,1\},
		\end{aligned}
		\label{eq:raa}
	\end{equation}
	here $y_{b,e,u}[k]=1$ means that node $b$ assigns element $e$ to D-UAV $u$ at slot $k$. We assume the orientation is held constant over each time-slot $k$. And, we assume mechanical transients and rotation energy are neglected.
	
	To incorporate the severity of the post-disaster propagation environment, we develop a disaster-severity-aware, element-level RAA channel model for the C2 links from the UGV and UAV-BS to the D-UAVs. We use $L_{b,u,\text{direct}}[k]$ to denote the direct path of the from UGV or UAV-BS to D-UAV link at slot $k$ and $\calS_{b,u}[k]$ to denote the set of shortest paths reflected by the collapsed building along the direct path. Each $\ell[k]\in\calS_{b,u}[k]$ is associated with its own surface interaction point $\vct r_{b,u}^{\ell[k]}=[x_{\ell[k]},y_{\ell[k]},z_{\ell[k]}]$. For each reflected path, a single surface interaction point $\vct r_{b,u}^{\ell[k]}$ is selected based on the array-center geometry and shared by all elements of the UPA. For each element $e$, however, the distance and departure direction from its phase center $\vct q_{b,e}[k]$ to this interaction point are calculated individually. For notational compactness, $\zeta[k]\in\{L_{b,u,\text{direct}}[k]\cup\calS_{b,u}[k]\}$ denotes one propagation path.
	
	For the direct path, the path length and unit departure direction are $d_{b,e,u}^{L_{b,u,\text{direct}}}[k]=\|\vct q_u[k]-\vct q_{b,e}[k]\|$ and $\widehat{\vct u}_{b,e,u}^{L_{b,u,\text{direct}}}[k]=(\vct q_u[k]-\vct q_{b,e}[k])/d_{b,e,u}^{L_{b,u,\text{direct}}}[k]$, respectively. For each $\ell[k]\in\calS_{b,u}[k]$, they are $d_{b,e,u}^{\ell}[k]=\|\vct r_{b,u}^{\ell[k]}-\vct q_{b,e}[k]\|+\|\vct q_u[k]-\vct r_{b,u}^{\ell[k]}\|$ and $\widehat{\vct u}_{b,e,u}^{\ell}[k]=(\vct r_{b,u}^{\ell[k]}-\vct q_{b,e}[k])/\|\vct r_{b,u}^{\ell[k]}-\vct q_{b,e}[k]\|$, respectively. For a propagation path $\zeta[k]$, $\alpha_{b,u}^{\zeta}$, $L_{b,u}^{\zeta}[k]$, $\kappa_{b,u}^{\zeta}[k]$, and $\phi_{b,e,u}^{\zeta}[k]$ denote its path-loss exponent, aggregate attenuation incorporating blockage, shadowing, the Doppler proxy, and excess attenuation of reflected propagation, nonnegative Rician power weight, and residual phase, respectively. Following the Rician direct/scattered power split, $\kappa_{b,u}^{L_{b,u,\text{direct}}}[k]=K_{b,u}^{\rm Ric}/(K_{b,u}^{\rm Ric}+1)$ and, when $\calS_{b,u}[k]\ne\varnothing$, $\kappa_{b,u}^{\ell}[k]=1/\{(K_{b,u}^{\rm Ric}+1)|\calS_{b,u}[k]|\}$ for every $\ell[k]\in\calS_{b,u}[k]$. Based on the RAA channel model proposed in \cite{zheng2026racommsensing}, we define
	\begin{equation}
		\begin{aligned}
			g_{b,e,u}^{\zeta}[k]&=G_0
			\big[(\vct f_b[k])^{\mathsf T}\widehat{\vct u}_{b,e,u}^{\zeta}[k]\big]_+^{2\nu_b},\\
			a_{b,e,u}^{\zeta}[k]&=
			\sqrt{\beta_0g_{b,e,u}^{\zeta}[k]\kappa_{b,u}^{\zeta}[k]}\\
			&\quad\times(d_{b,e,u}^{\zeta}[k])^{-\alpha_{b,u}^{\zeta}/2}
			10^{-L_{b,u}^{\zeta}[k]/20},\\
			h_{b,e,u}[k]&=a_{b,e,u}^{L_{b,u,\text{direct}}}[k]
			e^{-\mathrm j2\pi d_{b,e,u}^{L_{b,u,\text{direct}}}[k]/\lambda
				+\mathrm j\phi_{b,e,u}^{L_{b,u,\text{direct}}}[k]}\\
			&\quad+\sum_{\ell[k]\in\calS_{b,u}[k]}a_{b,e,u}^{\ell}[k]
			e^{-\mathrm j2\pi d_{b,e,u}^{\ell}[k]/\lambda
				+\mathrm j\phi_{b,e,u}^{\ell}[k]}.
		\end{aligned}
		\label{eq:channel}
	\end{equation}
	Here, $[x]_+=\max\{x,0\}$, $g_{b,e,u}^{\zeta}[k]$ and $a_{b,e,u}^{\zeta}[k]$ are the directional element gain and nonnegative path amplitude, respectively, $h_{b,e,u}[k]$ is the complex element channel, and $\mathrm j^2=-1$. The pair $(G_0,\nu_b)$ specifies the cosine-power radiation pattern, $\beta_0$ is the reference power gain at 1~m, and $\lambda$ is the wavelength. The channel vector is $\vct h_{b,u}[k]=[h_{b,e,u}[k]]_{e\in\calE_b}$.
	
	The number of assigned elements and the corresponding selection matrix are $N_{b,u}[k]=\sum_{e\in\calE_b}y_{b,e,u}[k]$ and $\vct Y_{b,u}[k]=\operatorname{diag}((y_{b,e,u}[k])_{e\in\calE_b})$, respectively, and the selected channel is $\widetilde{\vct h}_{b,u}[k]=\vct Y_{b,u}[k]\vct h_{b,u}[k]$. Let $P_b$ denote the fixed RAA transmit power of UGV or UAV-BS $b$. The power allocated to D-UAV $u$ is
	\begin{equation}
		P_{b,u}[k]
		=P_b N_{b,u}[k]\Big(\sum_{f\in\calU}N_{b,f}[k]\Big)^{-1},
		\qquad
		\sum_{u\in\calU}P_{b,u}[k]\le P_b.
		\label{eq:power}
	\end{equation}
	where $P_{b,u}[k]=0$ for all $u$ when the denominator is zero. Thus, the maximum-ratio transmit beamformer is
	\begin{equation}
		\vct w_{b,u}[k]=
		\|\widetilde{\vct h}_{b,u}[k]\|^{-1}
		\widetilde{\vct h}_{b,u}^*[k].
	\end{equation}
	Here, $(\cdot)^*$ denotes elementwise complex conjugation, and $\vct w_{b,u}[k]$ is the unit-norm maximum-ratio transmit (MRT) beamformer. The displayed expression applies when $\|\widetilde{\vct h}_{b,u}[k]\|>0$; otherwise, $\vct w_{b,u}[k]=\vct 0$. Thus, the selected element channels are coherently combined within node $b$, with $\widetilde{\vct h}_{b,u}^{\mathsf T}[k]\vct w_{b,u}[k]=\|\widetilde{\vct h}_{b,u}[k]\|$.
	
	We assume the D-UAVs using orthogonal C2 resources. On the resource assigned to D-UAV $u$, the UGV and UAV-BS convey the same C2 information, while each node forms its MRT beam independently and no inter-node carrier-phase synchronization is assumed. To account for residual channel-quality degradation and uncertainty under post-disaster conditions, we further introduce a nonnegative fade margin $F_u^{\rm des}[k]$ (in dB). Applying this common margin to the noncoherently combined useful power, and under the noncoherent joint-transmission model \cite{tanbourgi2014noncoherent}, the resulting C2 SNR is
	\begin{equation}
		\gamma_{u,\mathrm{eff}}[k]
		=\sigma^{-2}10^{-F_u^{\rm des}[k]/10}
		\sum_{b\in\calB}P_{b,u}[k]
		\big|\widetilde{\vct h}_{b,u}^{\mathsf T}[k]\vct w_{b,u}[k]\big|^2.
		\label{eq:snr}
	\end{equation}
	Here, $\sigma^2$ is the receiver noise power on one D-UAV resource. Since a common margin is assumed for the two support links serving D-UAV $u$ at slot $k$, the factor $10^{-F_u^{\rm des}[k]/10}$ scales their combined received power. Thus, $F_u^{\rm des}[k]=0$ recovers the nominal C2 SNR, whereas a larger value represents poorer post-disaster channel quality and yields a more conservative C2-link evaluation.
	
	\subsection{Joint Objective and Problem Formulation}
	
	To ensure reliable C2 connectivity during delivery operations, we require the worst C2-link SNR of each D-UAV to be no lower than a prescribed threshold $\Gamma$ (in dB). For task $m$, define completion time $\tau_m$, lateness $\varsigma_m=[\tau_m-D_m]_+$, and mission completion time $T_c=\max\tau_m$. Thus, the weakest C2-link margin, normalized total lateness, and mean C2-link SNR deficit are $M_{\min}=\min_{(u,k)\in\calI}(\gamma_{u,\mathrm{eff}}[k]-\Gamma)$, $\Lambda=T^{-1}\sum_{m \in \calM}\varsigma_m$, and $D \triangleq |\mathcal{I}|^{-1} \sum_{(u,k)\in\mathcal{I}} \left[\Gamma-\gamma_{u,\mathrm{eff}}[k]\right]_+$, respectively. Let $E_{\rm sc}$ be the energy scale and $\omega_M,\omega_T,\omega_E,\omega_L,\omega_D\ge0$ be weights. The decision variable $\mathcal V=(\vct c,\{\q_j[k]\},\{\delta_{m,p}[k]\},\{\vct f_b[k]\},\{y_{b,e,u}[k]\})$. The resulting optimization problem define as:
	\begin{equation*}
		\begin{aligned}
			\mathbf P_0:\ \min_{\mathcal V}\quad
			F(\mathcal V)=&-\omega_MM_{\min}+\omega_TT_c/T
			+\omega_EE_{\rm tot}/E_{\rm sc}\\
			&+\omega_L\Lambda+\omega_DD\\
			\mathrm{s.t.}\quad&\text{\redeqref{eq:taskmob}},\
			\text{\redeqref{eq:raa}},\
			\text{\redeqref{eq:power}}.
		\end{aligned}
	\end{equation*}
	
	\section{Proposed CF-GAAO Algorithm}
	\label{sec:algorithm}
	
	Problem $\mathbf P_0$ couples combinatorial scheduling with nonconvex trajectory and RAA configuration. CF-GAAO separates these variables while retaining the original model as the final evaluator: a feasibility-driven GA searches task assignments and visit orders, and a C2-aware AO refines the continuous variables over the schedule-induced active links. The two stages are alternated iteratively, with each update evaluated under the original model until convergence.
	
	\subsection{Feasibility-Driven Genetic Algorithm}
	
	Each chromosome $\vct c=(\vct z,\boldsymbol\pi)$ encodes the task assignment $\vct z$ and the visit order $\boldsymbol\pi$ of each delivery platform. After crossover and mutation, decoder-guided repair and screening retain only schedules satisfying \redeqref{eq:taskmob}. Given the current continuous variables, the schedule subproblem is
	\begin{equation*}
		\mathbf P_1:\quad
		\min_{\vct c=(\vct z,\boldsymbol\pi)}F(\vct c)
		\quad\mathrm{s.t.}\quad \text{\redeqref{eq:taskmob}}.
	\end{equation*}
	
	For low-cost candidate evaluation, we construct
	\begin{equation*}
		\widetilde F(\vct c)=
		-\omega_M\widetilde M_{\min}
		+\omega_T\frac{\widetilde T_c}{T}
		+\omega_E\frac{\widetilde E_{\rm tot}}{E_{\rm sc}}
		+\omega_L\widetilde\Lambda
		+\omega_D\widetilde D .
	\end{equation*}
	Here, $\widetilde T_c$ and $\widetilde\Lambda$ are obtained from the decoded routes and service times, $\widetilde E_{\rm tot}$ from the corresponding travel distances and propulsion costs, and $\widetilde M_{\min}$ and $\widetilde D$ from geometry-based C2-SNR estimates using link distances, path loss, transmit power, and array gain. Candidates are ranked by $\widetilde F(\vct c)$, with the first $N_{\rm q}$ and another $N_{\rm d}$ assignment-diverse candidates selected for exact evaluation, where
	$
	d_{\rm asg}(\vct c,\bar{\vct c})=\frac12|\vct z-\bar{\vct z}|_1.
	$
	Together with the incumbent, they are evaluated under the original model within budget $N_e$, and the best feasible candidate is retained.
	\subsection{C2-Aware Alternating Optimization}
	
	For the selected schedule $\vct c^\star$, let $\vct Q=\{\vct q_j[k]\}_{j,k}$ and $\boldsymbol\theta=(\{\vct f_b[k]\}_{b,k},\{y_{b,e,u}[k]\}_{b,e,u,k})$ collect the trajectory and RAA variables. The continuous-stage subproblem is
	\begin{equation*}
		\mathbf P_2:\quad
		\min_{\vct Q,\boldsymbol\theta}F(\vct c^\star,\vct Q,\boldsymbol\theta)
		\quad\mathrm{s.t.}\quad
		\text{\redeqref{eq:taskmob}},\text{\redeqref{eq:raa}},\text{\redeqref{eq:power}}.
	\end{equation*}
	Problem $\mathbf P_2$ remains nonconvex because $M_{\min}$ and $D$ are nonsmooth, the RAA channel couples $\vct Q$ and $\boldsymbol\theta$, and $y_{b,e,u}[k]$ is binary. The AO is C2-aware by adapting the trajectories and RAA configurations to improve the weakest active C2 link and reduce C2-SNR deficits.
	
	Introduce $\eta$ and $\xi_{u,k}\ge0$ with $\eta\le\gamma_{u,\mathrm{eff}}[k]-\Gamma$ and $\xi_{u,k}\ge[\Gamma-\gamma_{u,\mathrm{eff}}[k]]_+$ for $(u,k)\in\calI$. These bounds are tight when $\omega_M,\omega_D>0$. For a trajectory or boresight block $i$ with vectorized variable $\vct x_i$, let $\gamma_{u,i}^{(\iota)}[k]$ be the exact effective C2-SNR at the current point. The C2-aware trust-region surrogate is
	
	\begin{equation}
		\begin{aligned}
			\widetilde\gamma_{u,i}^{(\iota)}[k](\vct x_i)
			&=\gamma_{u,i}^{(\iota)}[k]
			+(\vct g_{u,i}^{(\iota)}[k])^{\mathsf T}
			(\vct x_i-\vct x_i^{(\iota)})\\[-1mm]
			&\quad-\tfrac12 L_{u,i}^{(\iota)}[k]
			\|\vct x_i-\vct x_i^{(\iota)}\|^2,\quad
			\|\vct x_i-\vct x_i^{(\iota)}\|\le\Delta_i^{(\iota)}.
		\end{aligned}
		\label{eq:tr_surrogate}
	\end{equation}
	Here, $\vct g_{u,i}^{(\iota)}[k]$ is the central-difference gradient, $\Delta_i^{(\iota)}$ is the trust-region radius, and $L_{u,i}^{(\iota)}[k]\ge0$ is the curvature coefficient. The surrogate is value-exact at $\vct x_i^{(\iota)}$. A sampled exact-channel audit increases $L_{u,i}^{(\iota)}[k]$ or shrinks $\Delta_i^{(\iota)}$ until the local lower-bound condition holds. Element shares are relaxed during the local update, recovered as exclusive binary assignments using element gains, and then re-evaluated under the original model.
	
\begin{algorithm}[!t] 
	\caption{Proposed CF-GAAO Algorithm} 
	\label{alg:gaao} 
	\vspace{-1mm} 
	\scriptsize 
	\setlength{\algorithmicindent}{0.8em} 
	\setlength{\parskip}{0pt} 
	\setlength{\itemsep}{0pt} 
	\begin{algorithmic}[1] 
		\REQUIRE Feasible $\mathcal V^{(0)}$; 
		$R,G,N_{\rm pop},N_{\rm q},N_{\rm d},N_e,I_{\max}$; 
		$\epsilon$; trust-region parameters. 
		\ENSURE Exact-model-audited feasible solution $\mathcal V^\star$. 
		
		\STATE $\mathcal V^\star\leftarrow\mathcal V^{(0)}$. 
		
		\FOR{$r=0,\ldots,R-1$} 
		
		\STATE \parbox[t]{\linewidth}{%
			\textbf{Feasibility-Driven GA:} 
			construct $\mathcal P_0$ from the incumbent, heuristic, and random schedules; 
			decode, repair, and retain only schedules satisfying \redeqref{eq:taskmob}.%
		} 
		
		\FOR{$g=0,\ldots,G-1$} 
		
		\STATE \parbox[t]{\linewidth}{%
			Decode each $\vct c\in\mathcal P_g$ and evaluate the C2-aware proxy 
			$\widetilde F(\vct c)$ from route/service costs and geometry-based C2 estimates.%
		} 
		
		\STATE \parbox[t]{\linewidth}{%
			Generate offspring by selection, crossover, and mutation.%
		} 
		
		\STATE \parbox[t]{\linewidth}{%
			Restore valid task assignments, payload and route/service feasibility; 
			discard unrepaired schedules violating \redeqref{eq:taskmob}.%
		} 
		
		\STATE \parbox[t]{\linewidth}{%
			Deduplicate feasible chromosomes and refill $\mathcal P_{g+1}$ 
			to $N_{\rm pop}$.%
		} 
		
		\ENDFOR 
		
		\STATE \parbox[t]{\linewidth}{%
			Select quality candidates 
			$\mathcal C_{\rm q}\leftarrow 
			\operatorname{Top}_{N_{\rm q}}(\mathcal P_G;\widetilde F)$ 
			and assignment-diverse candidates 
			$\mathcal C_{\rm d}\leftarrow 
			\operatorname{MaxMin}_{N_{\rm d}}(\mathcal P_G;d_{\rm asg})$.%
		} 
		
		\STATE \parbox[t]{\linewidth}{%
			$\mathcal C_e\leftarrow 
			\mathcal C_{\rm q}\cup\mathcal C_{\rm d}\cup\{\vct c^{(r)}\}$, 
			with $|\mathcal C_e|\le N_e$.%
		} 
		
		\STATE \parbox[t]{\linewidth}{%
			Audit $\mathcal C_e$ using the original model and retain the 
			best feasible schedule $\vct c^\star$.%
		} 
		
		\STATE \parbox[t]{\linewidth}{%
			\textbf{C2-Aware AO:} 
			initialize $(\vct Q^{(0)},\boldsymbol\theta^{(0)})$ for $\vct c^\star$.%
		} 
		
		\FOR{$\iota=0,\ldots,I_{\max}-1$} 
		
		\STATE \parbox[t]{\linewidth}{%
			Evaluate the exact C2 SNRs over the schedule-induced active set 
			$\mathcal I$ and identify the weakest and SNR-deficient links.%
		} 
		
		\FOR{each trajectory or boresight block $\vct x_i$} 
		
		\STATE \parbox[t]{\linewidth}{%
			Construct $\widetilde\gamma_{u,i}^{(\iota)}[k]$ 
			in \redeqref{eq:tr_surrogate} for $(u,k)\in\mathcal I$.%
		} 
		
		\STATE \parbox[t]{\linewidth}{%
			Update $\vct x_i$ within the trust region using 
			$\eta\le\widetilde\gamma_{u,i}^{(\iota)}[k]-\Gamma$ and 
			$\xi_{u,k}\ge\Gamma-\widetilde\gamma_{u,i}^{(\iota)}[k]$, 
			thereby improving the weakest margin and suppressing C2-SNR deficits 
			while accounting for mobility cost.%
		} 
		
		\STATE \parbox[t]{\linewidth}{%
			Audit the update with the exact channel; 
			if rejected, shrink the trust region, increase the local curvature, 
			and backtrack.%
		} 
		
		\ENDFOR 
		
		\STATE \parbox[t]{\linewidth}{%
			Recover exclusive binary $y_{b,e,u}[k]$ from the relaxed 
			element shares using exact element gains.%
		} 
		
		\STATE \parbox[t]{\linewidth}{%
			Re-evaluate the recovered trajectory--RAA solution under 
			\redeqref{eq:channel}--\redeqref{eq:power}.%
		} 
		
		\STATE \parbox[t]{\linewidth}{%
			\textbf{break} if the exact AO improvement is no larger than $\epsilon$.%
		} 
		
		\ENDFOR 
		
		\STATE \parbox[t]{\linewidth}{%
			Let $\widehat{\mathcal V}^{(r+1)}$ be the recovered candidate.%
		} 
		
		\STATE \parbox[t]{\linewidth}{%
			$\mathcal V^{(r+1)}\leftarrow 
			\widehat{\mathcal V}^{(r+1)}$ if it is feasible and nonworsening 
			under the original model; otherwise $\mathcal V^{(r)}$.%
		} 
		
		\STATE \parbox[t]{\linewidth}{%
			Update $\mathcal V^\star$; \textbf{break} if 
			$|F(\mathcal V^{(r+1)})-F(\mathcal V^{(r)})|\le\epsilon$.%
		} 
		
		\ENDFOR 
		
		\RETURN $\mathcal V^\star$. 
	\end{algorithmic} 
	\vspace{-1mm} 
\end{algorithm}

	The overall algorithm is summarized in Algorithm~\ref{alg:gaao}, where $R$, $G$, $N_{\rm pop}$, and $I_{\max}$ denote the maximum numbers of outer iterations, GA generations, population size, and AO refinement iterations, respectively.

	\section{Simulation Results}
	\label{sec:results}
	
	Simulations consider a $2000\,\mathrm m\times2000\,\mathrm m$ post-disaster map with one depot, six tasks, two D-UAVs, one UGV, and one UAV-BS over $T=300\,\mathrm{s}$ and $\Delta=1\,\mathrm{s}$. The D-UAVs cruise at $100\,\mathrm m$ and descend to $5\,\mathrm m$ for delivery, while the UAV-BS operates at $120\,\mathrm m$. Both support nodes use half-wavelength $4\times4$ UPAs at $2.4\,\mathrm{GHz}$ over orthogonal $5\,\mathrm{MHz}$ C2 resources, with $\Gamma=15\,\mathrm{dB}$ and a default $3\,\mathrm{dB}$ margin for residual blockage, shadowing, and channel uncertainty. We set $(\omega_M,\omega_T,\omega_E,\omega_L,\omega_D)=(18,340,120,5400,18)$, $E_{\rm sc}=1.8\,\mathrm{MJ}$, $G=60$, $N_{\rm pop}=160$, and $N_e=48$. All schemes use the same 50 independent channel samples at margins $\{0,3,6,9,12\}\,\mathrm{dB}$; an active link--slot is in outage when $\gamma_{u,\mathrm{eff}}[k]<\Gamma$. Five baselines are used: \textbf{Aerial-only scheme} disables UGV C2 transmission and relies only on the UAV-BS; \textbf{Ground-only scheme} disables UAV-BS transmission and motion and relies only on the UGV; \textbf{Static antenna scheme} fixes each RAA direction; \textbf{Fixed UAV-BS scheme} fixes the UAV-BS position while retaining GA and RAA optimization; and \textbf{Fixed schedule scheme} fixes the task plan.
	
	\begin{figure}[!ht]
		\centering
		\includegraphics[width=0.48\columnwidth]{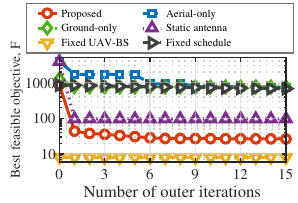}
		\caption{Convergence performance for the six schemes.}
		\label{fig:convergence}
	\end{figure}

	Fig.~\redref{fig:convergence} compares the convergence performance of the six schemes. All schemes converge; except for Fixed UAV-BS scheme, the proposed scheme converges fastest and achieves the lowest final objective. Fixed UAV-BS attains an even lower objective because its stationary deployment consumes less propulsion energy.
	
	\begin{table}[h]
		\centering
		\caption{Performance comparison at a $3\,\mathrm{dB}$ fade margin.}
		\label{tab:results}
		\scriptsize
		\setlength{\tabcolsep}{2.0pt}
		\renewcommand{\arraystretch}{0.95}
		\resizebox{0.86\columnwidth}{!}{%
			\begin{tabular}{@{}lccccc@{}}
				\toprule
				Scheme
				& \makecell{Min. C2\\SNR\\(dB)}
				& \makecell{Outage over active\\link--slot samples\\(\%)}
				& \makecell{Lateness\\(s)}
				& \makecell{Completion\\(s)}
				& \makecell{Propulsion\\energy\\(MJ)}\\
				\midrule
				Proposed
				& 28.60$\uparrow$ & 0.00$\downarrow$ & 0$\downarrow$ & 151 & 1.503\\
				
				Aerial-only
				& 16.26 & 0.30 & 25$\uparrow$ & 179$\uparrow$ & 1.616$\uparrow$\\
				
				Ground-only
				& $-8.62\downarrow$ & 45.27$\uparrow$ & 0$\downarrow$ & 132$\downarrow$ & 1.119\\
				
				Static antenna
				& 24.81 & 0.00$\downarrow$ & 0$\downarrow$ & 151 & 1.527\\
				
				Fixed UAV-BS
				& 27.24 & 0.00$\downarrow$ & 0$\downarrow$ & 146 & 0.943$\downarrow$\\
				
				Fixed schedule
				& $-7.97$ & 5.12 & 0$\downarrow$ & 146 & 1.262\\
				\bottomrule
			\end{tabular}%
		}
	\end{table}
	
	Table~\redref{tab:results} uses $\uparrow$ and $\downarrow$ to indicate column-wise maxima and minima. For the minimum C2 SNR, the proposed scheme achieves the highest value while keeping completion time and propulsion energy at reasonable levels, demonstrating its ability to strengthen C2 assurance without significantly compromising delivery performance. In terms of outage probability, it achieves zero outage, whereas the Ground-only and Fixed schedule schemes experience notable outages. Regarding delivery performance, the proposed scheme completes all tasks on time, while the Aerial-only scheme exhibits the largest task lateness, longest completion time, and highest propulsion energy despite maintaining a moderate minimum C2 SNR and a low outage probability. This indicates that aerial-only support can provide a certain level of C2 assurance but fails to effectively balance communication reliability and delivery efficiency.

	\begin{figure}[!t]
		\centering
		\includegraphics[width=0.77\columnwidth]{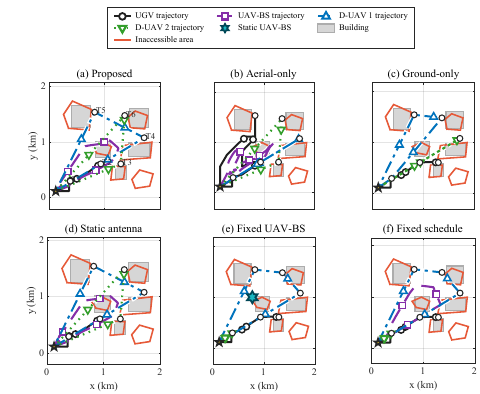}
		\caption{Optimized trajectories of the six schemes.}
		\label{fig:trajectory}
	\end{figure}
	
	Fig.~\redref{fig:trajectory} compares the optimized trajectories of the six schemes. In the proposed scheme, the UGV serves the nearby task $T_1$ while providing local C2 support, the D-UAVs divide the remaining tasks, and the UAV-BS moves among favorable locations without closely tracking them, thus preserving near-direct delivery routes. By contrast, in the Aerial-only and Ground-only schemes, tasks tend to be assigned to regions better covered by the remaining C2 support node, indicating that limited C2 support also restricts delivery planning. The Static antenna scheme retains similar routes but yields poorer C2 performance, showing that adaptive RAA orientation improves communication without extra mobility. Likewise, fixing the UAV-BS reduces propulsion energy but removes spatial adaptability, while fixing the schedule limits the ability to avoid unfavorable C2 geometries. Overall, the results show that air--ground cooperation, RAA adaptation, UAV-BS mobility, and task scheduling jointly provide the flexibility needed for reliable and efficient delivery.
	
	\begin{figure}[!t]
		\centering
		\includegraphics[width=0.53\columnwidth]{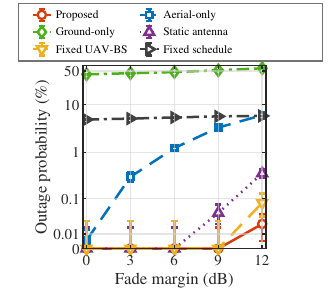}
		\caption{Six schemes outage probability under different fade margin.}
		\label{fig:fade-outage}
	\end{figure}
	
	Fig.~\redref{fig:fade-outage} compares the outage probability of all schemes under different post-disaster fade margins. As the fade margin increases, all schemes experience higher outage probabilities, with the Aerial-only, Ground-only, and Fixed schedule schemes exhibiting the most pronounced degradation, indicating their limited robustness to severe post-disaster channel fading. In contrast, the proposed scheme consistently achieves lower outage than the Static antenna and Fixed UAV-BS schemes, demonstrating the advantage of jointly optimizing adaptive RAA orientation and UAV-BS mobility in maintaining reliable C2 connectivity under severe fading.
	
	\section{Conclusion}
	
	This paper developed an air-ground cooperative mobile-RAA system for reliable post-disaster UAV delivery. Delivery-task assignment and sequencing, platform trajectories, and RAA configurations were jointly optimized using CF-GAAO. The results demonstrate that the coordinated air-ground mobility and adaptive RAA design is well suited to varying post-disaster conditions, maintaining reliable C2 connectivity while ensuring timely delivery with reasonable propulsion energy.
	
	\bibliographystyle{IEEEtran}
	\bibliography{references}

@IEEEtranBSTCTL{IEEEexample:BSTcontrol,
  CTLuse_forced_etal       = "yes",
  CTLmax_names_forced_etal = "2",
  CTLnames_show_etal       = "1"
}

@article{zheng2026ra,
  author  = {Beixiong Zheng and Qingjie Wu and Tiantian Ma and Rui Zhang},
  title   = {Rotatable Antenna-Enabled Wireless Communication: Modeling and Optimization},
  journal = {IEEE Transactions on Communications},
  volume  = {74},
  pages   = {6825--6842},
  year    = {2026},
  doi     = {10.1109/TCOMM.2026.3672230}
}

@article{li2026raslae,
  author  = {Shuaijun Li and Jie Tang and Beixiong Zheng and Lipeng Zhu and Cui Yang and Nan Zhao and Xiu Yin Zhang and Kai-Kit Wong},
  title   = {Rotatable Antenna System Empowered Low-Altitude Economy: Opportunities and Challenges},
  journal = {IEEE Wireless Communications},
  volume  = {33},
  number  = {1},
  pages   = {116--123},
  year    = {2026},
  doi     = {10.1109/MWC.2025.3628811}
}

@article{zheng2026racommsensing,
  author  = {Beixiong Zheng and Tiantian Ma and Changsheng You and Jie Tang and Robert Schober and Rui Zhang},
  title   = {Rotatable Antenna Enabled Wireless Communication and Sensing: Opportunities and Challenges},
  journal = {IEEE Wireless Communications},
  volume  = {33},
  number  = {3},
  pages   = {134--141},
  year    = {2026},
  doi     = {10.1109/MWC.2025.3611919}
}

@article{tanbourgi2014noncoherent,
  author  = {Ralph Tanbourgi and Sarabjot Singh and Jeffrey G. Andrews and Friedrich K. Jondral},
  title   = {A Tractable Model for Noncoherent Joint-Transmission Base Station Cooperation},
  journal = {IEEE Transactions on Wireless Communications},
  volume  = {13},
  number  = {9},
  pages   = {4959--4973},
  year    = {2014},
  doi     = {10.1109/TWC.2014.2340860}
}

@article{zeng2019rotaryenergy,
  author  = {Yong Zeng and Jie Xu and Rui Zhang},
  title   = {Energy Minimization for Wireless Communication With Rotary-Wing {UAV}},
  journal = {IEEE Transactions on Wireless Communications},
  volume  = {18},
  number  = {4},
  pages   = {2329--2345},
  year    = {2019},
  doi     = {10.1109/TWC.2019.2902559}
}

@article{wu2026radiomapdelivery,
  author  = {Fahui Wu and Zhijie Wang and Jiangling Cao and Shi Peng and Yu Xu and Yunfei Gao and Qinghua Wu and Dingcheng Yang},
  title   = {Radio Map-Based Delivery Sequence Design and Trajectory Optimization in {UAV} Cargo Delivery Systems},
  journal = {IEEE Transactions on Machine Learning in Communications and Networking},
  volume  = {4},
  pages   = {17--32},
  year    = {2026},
  doi     = {10.1109/TMLCN.2025.3639348}
}

@ARTICLE{yu2024radiomap,
  author={Chen, Yujing and Yang, Dingcheng and Xiao, Lin and Wu, Fahui and Xu, Yu},
  journal={IEEE Transactions on Vehicular Technology}, 
  title={Optimal Trajectory Design for Unmanned Aerial Vehicle Cargo Pickup and Delivery System Based on Radio Map}, 
  year={2024},
  volume={73},
  number={8},
  pages={11706--11718},
  doi={10.1109/TVT.2024.3382170}
  }

@ARTICLE{kong2024radiomap,
  author={Duo, Bin and Kong, Aoqi and Wu, Qingqing and Yuan, Xiaojun and Li, Yonghui},
  journal={IEEE Transactions on Intelligent Transportation Systems}, 
  title={Joint Path and Pick-Up Design for Connectivity-Aware UAV-Enabled Multi-Package Delivery}, 
  year={2024},
  volume={25},
  number={12},
  pages={20017--20031},
  doi={10.1109/TITS.2024.3467329}
  }

@article{lv2026passdelivery,
  author  = {Suyu Lv and Meng Li and Qi Li and Yuanwei Liu},
  title   = {Pinching-Antenna System ({PASS})-Enabled {UAV} Delivery},
  journal = {IEEE Transactions on Communications},
  volume  = {74},
  pages   = {8075--8091},
  year    = {2026},
  doi     = {10.1109/TCOMM.2026.3681648}
}

@article{zhang2026raammuav,
  author  = {Xuzhong Zhang and Lin Xiang and Jiaheng Wang and Xiqi Gao and Derrick Wing Kwan Ng and Robert Schober},
  title   = {Rotatable Antenna Array Enabled UAV mmWave Massive MIMO Communication},
  journal = {IEEE Transactions on Communications},
  volume  = {74},
  pages   = {1219--1236},
  year    = {2026},
  doi     = {10.1109/TCOMM.2025.3622962}
}

@article{wang2026twotimescale6dara,
  author  = {Wen Wang and Yongming Huang and Wanli Ni and Cheng Zhang and Dongming Wang},
  title   = {Two-Timescale Optimization for Aerial Rotatable Antenna Array in Cell-Free Networks With Dynamic Users},
  journal = {IEEE Transactions on Wireless Communications},
  volume  = {25},
  pages   = {13181--13197},
  year    = {2026},
  doi     = {10.1109/TWC.2026.3668103}
}

@article{mei2006deployment,
  author  = {Yongguo Mei and Yung-Hsiang Lu and Y. Charlie Hu and C. S. George Lee},
  title   = {Deployment of Mobile Robots With Energy and Timing Constraints},
  journal = {IEEE Transactions on Robotics},
  volume  = {22},
  number  = {3},
  pages   = {507--522},
  year    = {2006},
  month   = jun,
  doi     = {10.1109/TRO.2006.875494}
}
	
\end{document}